\documentclass[twocolumn]{aastex701}

\newcommand{\gaia}{\textit{Gaia}}
\newcommand{\kepler}{\textit{Kepler}}
\newcommand{\tess}{TESS}
\newcommand{\dmag}{\Delta m}
\newcommand{\tbl}[1]{\texttt{#1}}

\shorttitle{Gaia DR4 and close stellar companions}
\shortauthors{Ziegler et al.}

\begin{document}

\title{An Imaging Benchmark for \gaia\ DR4 Recovery of Close Stellar Companions}

\correspondingauthor{Carl Ziegler}

\author[0000-0002-0619-7639]{Carl Ziegler}
\affiliation{Department of Physics, Engineering and Astronomy,
Stephen F. Austin State University, Nacogdoches, TX 75962, USA}
\email[show]{Carl.Ziegler@sfasu.edu}

\author[0000-0002-1917-9157]{Christoph Baranec}
\affiliation{Institute for Astronomy, University of Hawai`i at M\={a}noa,
Hilo, HI 96720, USA}
\email{baranec@hawaii.edu}

\author[0000-0002-5082-6332]{Ma\"{\i}ssa Salama}
\affiliation{Department of Astronomy and Astrophysics,
University of California, Santa Cruz, Santa Cruz, CA 95064, USA}
\email{msalama@ucsc.edu}

\author[0000-0001-7124-4094]{C\'{e}sar Brice\~{n}o}
\affiliation{Cerro Tololo Inter-American Observatory/NSF's NOIRLab,
Casilla 603, La Serena, Chile}
\email{cesar.briceno@noirlab.edu}

\author[0000-0002-0387-370X]{Reed Riddle}
\affiliation{Caltech Optical Observatories, California Institute of Technology,
Pasadena, CA 91125, USA}
\email{riddle@caltech.edu}

\begin{abstract}
High-resolution imaging has long been the standard method for finding close stellar companions, but each new \gaia\ data release resolves pairs at smaller separations. We measure how often the \gaia\ DR4 main catalog lists a close companion as a separate source using 4300 companions from three imaging samples: the Robo-AO and SOAR surveys of \kepler\ and \tess\ planet candidate hosts, and SOAR speckle measurements of nearby binaries made in 2016--2018, close to the DR4 epoch. DR4 resolves companions at least two to three times closer than DR2 did. About half of companions are recovered at $0\farcs18$ for near-equal-brightness pairs, $0\farcs27$ at a magnitude difference of 3, and $0\farcs64$ at 5, following $\theta_{50}=0\farcs184+(\dmag/6.35)^{3.27}$ arcsec. This limit predicts the recoveries in each sample, and in an independent sample of stars within 25\,pc, to within 4\%, with no significant dependence on primary brightness between $G\approx6$ and 16. Below $0\farcs15$, however, DR4 recovers only 12 of 983 SOAR companions, none closer than $0\farcs12$, although most are near-equal-brightness pairs, and its other source tables add only nine. Around stars brighter than $G=6$, DR4 recovers only 52 of 174 speckle pairs and 4 of 17 known companions within 25\,pc, where 83 and 16 are expected. Nearly all hosts of unrecovered, mostly near-equal companions within $0\farcs2$ show excess astrometric noise. DR4 is therefore a powerful tool for finding wider companions, but it does not replace high-resolution imaging for the closest companions, at roughly 25--160\,au for stars 130--900\,pc away, or for the brightest stars.
\end{abstract}

\keywords{\uat{Binary stars}{154}, \uat{High angular resolution}{2167}, \uat{Speckle interferometry}{1552}, \uat{Exoplanets}{498}}

\section{Introduction}\label{sec:intro}

Approximately half of solar-type stars have at least one stellar companion \citep{Raghavan2010}, and knowing which stars have close companions matters across astrophysics. Unresolved companions bias the photometry and inferred properties of stars in large surveys \citep{Sullivan2025}, while resolved pairs yield dynamical masses and trace how binaries form and evolve \citep{ElBadry2024}. For exoplanets, a companion within a few arcseconds dilutes transits and can mimic a planetary signal, and close companions appear to suppress the formation of planets around stars with companions within roughly 100\,au \citep{Kraus2016,Ziegler2021}. High-resolution imaging with adaptive optics and speckle interferometry has long been the standard method for finding these companions, and large surveys have now imaged thousands of stars, from the hosts of transiting planet candidates to volume-limited samples of nearby stars \citep[e.g.,][]{Law2014,Riddle2015,Furlan2017,Lamman2020,Lester2021,Salama2022,Clark2024,Vrijmoet2026}.

The \gaia\ mission \citep{Gaia2016} offers an alternative, because it can in principle resolve close pairs around every star in the sky without any additional observations. Before launch, simulations of its on-board detection predicted that it would detect the two stars of an equal-brightness pair separately when they were at least $0\farcs23$ apart along the scanning direction \citep{deBruijne2015}. Its sensitivity to close pairs has improved with each data release. Using companions detected in the Robo-AO \kepler\ survey, \citet[hereafter the DR2 recovery study]{Ziegler2018c} found that DR2 \citep{Gaia2018} recovered most companions down to about $1''$ but rarely resolved closer pairs. \citet{Brandeker2019} found that DR2 reached a contrast of only about 3\,mag at $1''$, EDR3 and DR3 improved on DR2 substantially but remained severely incomplete below about $0\farcs7$ \citep{Fabricius2021}, and the DR3 completeness of near-equal-brightness pairs falls to one-half at about $0\farcs6$ \citep{ElBadry2024}.

\gaia\ DR4, based on 66 months of observations with astrometry referred to epoch J2017.5, is the first release to use the full nominal mission data set \citep{GaiaDR4}. It resolves many more close pairs than DR3 at separations between about $0\farcs2$ and $0\farcs8$ \citep{Fabricius2026,Tokovinin2026}, and it adds catalogs of resolved pairs and non-single stars \citep{Dsilva2026,Arenou2026}. DR4 is also the first release to publish all 2.8 billion sources it processed, of which a curated subset of 2 billion forms the main catalog \citep{GaiaDR4}. Whether DR4 now reaches the separations probed by ground-based high-resolution imaging determines whether stars never imaged at high resolution can be screened for close companions with \gaia\ alone.

In this Letter, we test the sensitivity of DR4 to close companions using three samples measured with high-resolution imaging, which we treat on an equal footing: the Robo-AO \kepler\ survey \citep{Law2014,Baranec2016,Ziegler2017,Ziegler2018b} and the SOAR \tess\ survey \citep{Ziegler2020,Ziegler2021,Ziegler2026} of planet candidate hosts, and the SOAR speckle measurements of nearby binaries made in 2016--2018 \citep{Tokovinin2018b,Tokovinin2019}. We then test the results with an independent sample, the Robo-AO 25\,pc survey of nearby stars \citep{Salama2022}. Although two of the samples were selected as planet hosts, our results apply to companion searches around any star, and we close with a practical guide to using DR4 for this purpose (Section~\ref{sec:guide}).

\section{The Imaging Samples and the Search for Companions in DR4}\label{sec:methods}

The Robo-AO \kepler\ survey observed nearly every \kepler\ planet candidate host with the Robo-AO robotic laser adaptive optics system on the Palomar 1.5\,m and Kitt Peak 2.1\,m telescopes \citep{Baranec2014,JensenClem2018}, primarily in a long-pass filter beginning at 600\,nm (LP600). We use the 600 companion measurements around 558 \kepler\ objects of interest (KOIs) compiled for the DR2 recovery study. The SOAR \tess\ survey has observed \tess\ planet candidate hosts with speckle interferometry using HRCam \citep{Tokovinin2018} on the 4.1\,m Southern Astrophysical Research telescope in the $I$ band, resolving pairs as close as $0\farcs04$. We use the census of 731 companion measurements around 689 \tess\ hosts from the third survey paper (\citealt{Ziegler2026}; hereafter Survey III), adopting the most recent epoch for each companion.

The third sample consists of the pairs resolved with the same instrument in 2016--2018 by the long-term SOAR program of visual binaries \citep{Tokovinin2018b,Tokovinin2019}. Its targets are mostly known binaries: close pairs followed to determine their orbits, hierarchical multiple systems, Hipparcos binaries within 200\,pc, and neglected pairs from the Washington Double Star Catalog, together with binaries in the K2 fields and, in 2018, young stars in Orion OB1. Observations made for other programs, including the SOAR \tess\ survey, are published separately. We use the measurement closest to J2017.5 of each of 2969 pairs measured relative to their primaries, in 2827 systems, made in the $I$ band for 82\% of them and otherwise mostly in the Str\"omgren $y$ band. We refer to the three samples as Robo-AO \kepler, SOAR \tess, and SOAR 2016--2018.

\begin{figure*}[t]
\centering
\includegraphics[width=0.78\textwidth]{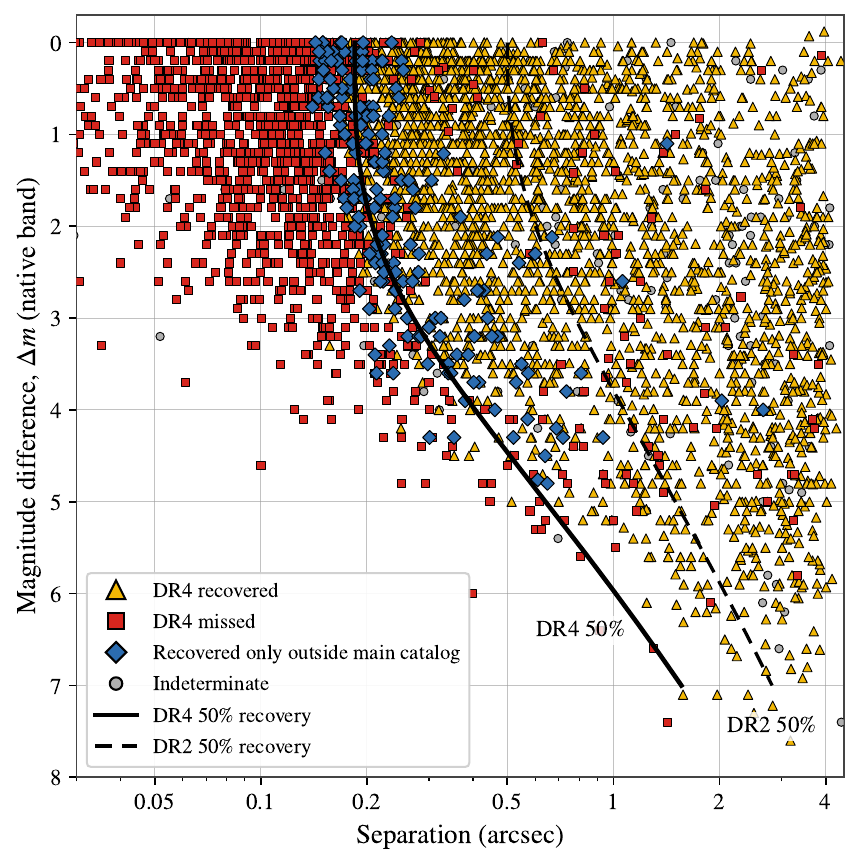}
\caption{Companions in the Robo-AO \kepler, SOAR \tess, and SOAR 2016--2018 samples plotted by separation and magnitude difference in the native imaging band. Gold triangles are recovered as separate sources in the \gaia\ DR4 main catalog, red squares are missed, and gray circles are indeterminate. Blue diamonds mark the 183 companions missed in the main catalog but recovered in \tbl{all\_source\_astrometry} (with \tbl{quality\_flag}~$=0$) or the SEAPipe table (Section~\ref{sec:other}). The solid line is the DR4 50\% recovery curve of Section~\ref{sec:curve}, fitted to companions of primaries no brighter than $G=6$, and the dashed line is the DR2 50\% recovery curve of the DR2 recovery study \citep{Ziegler2018c} as approximated in Survey III.}
\label{fig:map}
\end{figure*}

Together, the three samples cover complementary ranges of separation, contrast, and brightness (Figures~\ref{fig:map} and \ref{fig:brightness}). The SOAR 2016--2018 pairs are close, nearby, and bright: half lie within $0\farcs25$, their primaries have a median distance of 131\,pc and a median brightness of $G=8.7$, and 84\% were measured within a year of J2017.5. The planet candidate hosts, imaged regardless of whether they were known binaries, extend the test to fainter companions around fainter and more distant stars. The SOAR \tess\ hosts, imaged in 2018--2024, have a median distance of 444\,pc and $G=11.9$, and the Robo-AO \kepler\ hosts, imaged in 2012--2016, 889\,pc and $G=14.5$. Of their companions, 36\% and 46\% are at least 3\,mag fainter than their primaries, compared with 12\% of the SOAR 2016--2018 pairs. Of the SOAR \tess\ companions, 22\% lie within $0\farcs25$, while 81\% of the Robo-AO companions lie beyond $1''$. Together, the three samples contain 4300 companions around 4074 stars, at separations from $0\farcs02$ to $9''$ and around primaries from $G\approx3$ to 20. No star appears in more than one sample, and we use the full published samples without vetting individual detections.

As an independent test, we use the Robo-AO 25\,pc survey of 1157 stars, observed in the $i'$ band in 2012 and 2013, which detected 154 candidate companions between $0\farcs09$ and $4\farcs9$ around stars as bright as $G\approx3$. Because most companions within $1''$ of these nearby stars moved appreciably in their orbits before the DR4 epoch, we classify them both with our standard procedure and with one that allows for orbital motion, and do not use them in the fit (Appendix~\ref{app:pc25}).

For each imaged companion, we test whether DR4 lists a separate source where the imaging places it. We identified the DR4 counterpart of each target star and searched for a second source at the imaged separation and position angle, allowing for the motion of the stars between the imaging epoch and the DR4 reference epoch of J2017.5. A companion is recovered ($R$) when exactly one DR4 source lies within a small tolerance of its predicted position, missed ($M$) when no DR4 source lies near it, and indeterminate ($I$) otherwise, most often because the imaging has no published position angle. Because speckle position angles are known only modulo $180^\circ$ unless the quadrant of the companion was determined \citep{Tokovinin2019}, we also count a single DR4 source on the opposite side of the primary as recovered (Appendix~\ref{app:rules}). The match uses only positions, so it does not depend on the imaging bandpasses. We report the recovered fraction $R/N$, a conservative estimate, together with the upper bound $(R+I)/N$. We search the DR4 main catalog, \tbl{gaia\_source}, which nearly all crossmatches use, and in Section~\ref{sec:other} also the DR4 tables of sources outside it (Appendices~\ref{app:method}, \ref{app:validation}, and \ref{app:other}).

\begin{figure*}[t]
\centering
\includegraphics[width=0.88\textwidth]{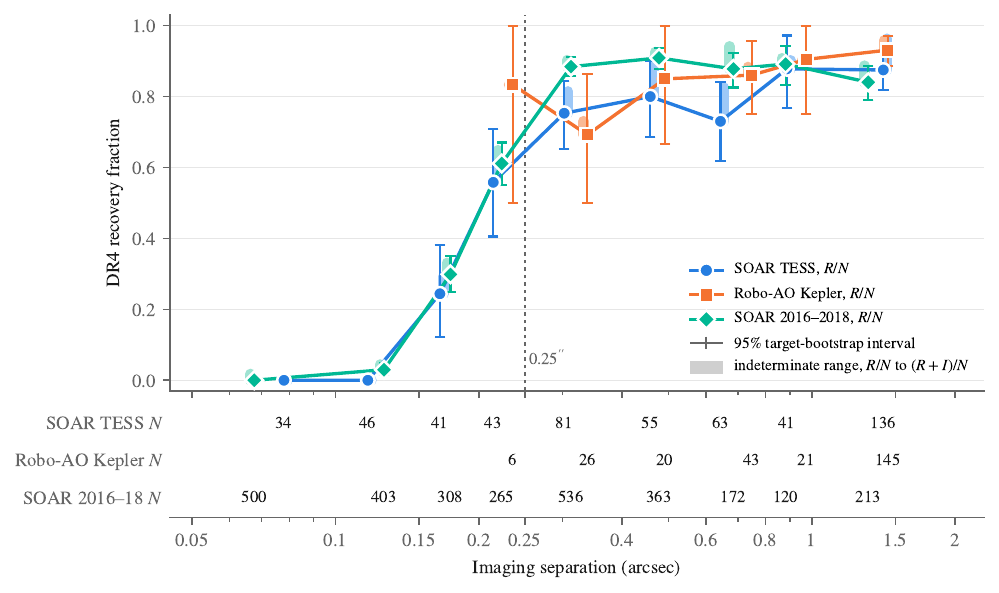}
\caption{Fraction of imaged companions recovered in the DR4 main catalog as a function of separation for SOAR \tess\ (circles), Robo-AO \kepler\ (squares), and SOAR 2016--2018 (diamonds). Filled markers show the recovered fraction $R/N$, counting a uniquely matched DR4 pair as recovered, with 95\% intervals from bootstrap resampling of host stars. Shaded bars extend to $(R+I)/N$, counting all indeterminate cases as recovered. Numbers below the panel give the number of companions in each bin.}
\label{fig:curve}
\end{figure*}

\begin{deluxetable*}{llrrrrcccc}[t]
\tablecaption{DR4 main-catalog recovery of imaged companions by separation. $R$, $I$, and $M$ are the numbers of recovered, indeterminate, and missed companions, and the 95\% interval on $R/N$ is from bootstrap resampling of host stars. $R_{\rm tc}/N$ is the recovered fraction when a unique identification of the target is also required. All primaries are included; 175 SOAR 2016--2018 pairs, mostly within $1''$, have primaries brighter than $G=6$ (Section~\ref{sec:bright}). The 619 companions beyond $2''$ are omitted. The companion-level crossmatch is available as a machine-readable table.\label{tab:acc}}
\tablehead{
\colhead{Sample} & \colhead{$\rho$ (arcsec)} & \colhead{$N$} & \colhead{$R$} & \colhead{$I$} & \colhead{$M$} & \colhead{$R/N$} & \colhead{95\% interval} & \colhead{$(R+I)/N$} & \colhead{$R_{\rm tc}/N$}}
\startdata
SOAR TESS & 0.00--0.10 & 34 & 0 & 0 & 34 & 0.00 & 0.00--0.08\tablenotemark{a} & 0.00 & 0.00 \\
SOAR TESS & 0.10--0.15 & 46 & 0 & 0 & 46 & 0.00 & 0.00--0.06\tablenotemark{a} & 0.00 & 0.00 \\
SOAR TESS & 0.15--0.20 & 41 & 10 & 2 & 29 & 0.24 & 0.12--0.38 & 0.29 & 0.07 \\
SOAR TESS & 0.20--0.25 & 43 & 24 & 3 & 16 & 0.56 & 0.41--0.71 & 0.63 & 0.28 \\
SOAR TESS & 0.25--0.40 & 81 & 61 & 5 & 15 & 0.75 & 0.65--0.84 & 0.81 & 0.58 \\
SOAR TESS & 0.40--0.60 & 55 & 44 & 6 & 5 & 0.80 & 0.68--0.90 & 0.91 & 0.76 \\
SOAR TESS & 0.60--0.80 & 63 & 46 & 6 & 11 & 0.73 & 0.62--0.84 & 0.83 & 0.73 \\
SOAR TESS & 0.80--1.00 & 41 & 36 & 1 & 4 & 0.88 & 0.77--0.97 & 0.90 & 0.88 \\
SOAR TESS & 1.00--2.00 & 136 & 119 & 12 & 5 & 0.88 & 0.82--0.93 & 0.96 & 0.88 \\
Robo-AO Kepler & 0.20--0.25 & 6 & 5 & 0 & 1 & 0.83 & 0.50--1.00 & 0.83 & 0.17 \\
Robo-AO Kepler & 0.25--0.40 & 26 & 18 & 1 & 7 & 0.69 & 0.50--0.86 & 0.73 & 0.46 \\
Robo-AO Kepler & 0.40--0.60 & 20 & 17 & 0 & 3 & 0.85 & 0.67--1.00 & 0.85 & 0.80 \\
Robo-AO Kepler & 0.60--0.80 & 43 & 37 & 1 & 5 & 0.86 & 0.75--0.96 & 0.88 & 0.84 \\
Robo-AO Kepler & 0.80--1.00 & 21 & 19 & 0 & 2 & 0.90 & 0.75--1.00 & 0.90 & 0.90 \\
Robo-AO Kepler & 1.00--2.00 & 145 & 135 & 4 & 6 & 0.93 & 0.89--0.97 & 0.96 & 0.93 \\
SOAR 2016--18 & 0.00--0.10 & 500 & 0 & 9 & 491 & 0.00 & 0.00--0.01\tablenotemark{a} & 0.02 & 0.00 \\
SOAR 2016--18 & 0.10--0.15 & 403 & 12 & 6 & 385 & 0.03 & 0.01--0.05 & 0.04 & 0.02 \\
SOAR 2016--18 & 0.15--0.20 & 308 & 92 & 10 & 206 & 0.30 & 0.25--0.35 & 0.33 & 0.17 \\
SOAR 2016--18 & 0.20--0.25 & 265 & 162 & 10 & 93 & 0.61 & 0.55--0.67 & 0.65 & 0.38 \\
SOAR 2016--18 & 0.25--0.40 & 536 & 474 & 10 & 52 & 0.88 & 0.86--0.91 & 0.90 & 0.64 \\
SOAR 2016--18 & 0.40--0.60 & 363 & 330 & 6 & 27 & 0.91 & 0.88--0.94 & 0.93 & 0.80 \\
SOAR 2016--18 & 0.60--0.80 & 172 & 151 & 11 & 10 & 0.88 & 0.83--0.92 & 0.94 & 0.80 \\
SOAR 2016--18 & 0.80--1.00 & 120 & 107 & 2 & 11 & 0.89 & 0.83--0.94 & 0.91 & 0.82 \\
SOAR 2016--18 & 1.00--2.00 & 213 & 179 & 10 & 24 & 0.84 & 0.79--0.89 & 0.89 & 0.77 \\
\enddata
\tablenotetext{a}{No recoveries; the upper value is the one-sided 95\% Clopper--Pearson limit.}
\end{deluxetable*}

\section{Results and Discussion}\label{sec:results}

\subsection{Separation Dependence of DR4 Recovery}\label{sec:sep}

Figures~\ref{fig:map} and \ref{fig:curve} and Table~\ref{tab:acc} show how DR4 recovery depends on separation. Recovery turns on sharply with separation. Of the 983 companions in the two SOAR samples closer than $0\farcs15$, 579 of them within 1\,mag of their primaries, DR4 recovers only 12, all between $0\farcs12$ and $0\farcs15$ and none in the SOAR \tess\ sample. This floor reflects the DR4 processing: solutions closer than $0\farcs12$ are treated as duplicates of a single source \citep{Fabricius2026}, and most transits of pairs closer than this are flagged as blended rather than resolved \citep{Babusiaux2026}. Between $0\farcs15$ and $0\farcs20$, DR4 recovers 102 of 349 companions (29\%), and between $0\farcs20$ and $0\farcs25$ it recovers 191 of 314 (61\%), including five of the six Robo-AO companions there, with the two SOAR samples in agreement in both bins. Beyond $0\farcs25$, the large majority of companions are recovered. Between $0\farcs25$ and $1''$, DR4 recovers 78\% of the SOAR \tess\ companions (95\% interval 72\%--83\%), 83\% of the Robo-AO \kepler\ companions (76\%--89\%), and 89\% of the SOAR 2016--2018 pairs (87\%--91\%), and between $1''$ and $2''$ it recovers 88\%, 93\%, and 84\%. These differences largely reflect the contrasts of the companions and, for the SOAR 2016--2018 pairs between $1''$ and $2''$, the brightness of their primaries (Sections~\ref{sec:curve} and \ref{sec:bright}).

\begin{deluxetable}{cccccc}[t]
\tabletypesize{\footnotesize}
\tablewidth{\columnwidth}
\tabcolsep=4pt
\tablecaption{Separation $\theta_{50}$ at which the recovered fraction reaches half its maximum ($p_{\rm max}/2\approx48\%$), as a function of magnitude difference, up to the largest contrasts that the fit constrains. ``Main'' values are from the fit to the DR4 main catalog in Section~\ref{sec:curve}, with 68\% bootstrap intervals, and ``All tables'' values are from the same fit when the DR4 tables outside the main catalog are also searched (Section~\ref{sec:other}). DR2 values are from the approximation of the DR2 recovery study in Survey III, which is unconstrained below $0\farcs5$ and optimistic for near-equal pairs (Section~\ref{sec:curve}), and the last column is the ratio of the DR2 and main-catalog values.\label{tab:theta}}
\tablehead{
\colhead{$\dmag$} & \colhead{Main} & \colhead{68\%} & \colhead{All tables} & \colhead{DR2} & \colhead{DR2/Main} \\
\colhead{(mag)} & \colhead{($''$)} & \colhead{($''$)} & \colhead{($''$)} & \colhead{($''$)} & \colhead{}}
\startdata
0 & 0.18 & 0.18--0.19 & 0.17 & 0.50 & 2.7 \\
1 & 0.19 & 0.18--0.19 & 0.17 & 0.52 & 2.8 \\
2 & 0.21 & 0.20--0.21 & 0.18 & 0.60 & 2.9 \\
3 & 0.27 & 0.27--0.28 & 0.23 & 0.78 & 2.9 \\
4 & 0.41 & 0.39--0.42 & 0.35 & 1.07 & 2.6 \\
5 & 0.64 & 0.61--0.67 & 0.58 & 1.50 & 2.3 \\
6 & 1.02 & 0.94--1.08 & 0.97 & 2.08 & 2.0 \\
\enddata
\end{deluxetable}

\subsection{Sensitivity as a Function of Separation and Contrast}\label{sec:curve}

Between $0\farcs25$ and $1''$, the two SOAR samples recover 94\% of the companions with magnitude differences under 2, but only 71\% of those 3--4\,mag fainter than their primaries and 45\% of those 4\,mag or more fainter, so fainter companions must be wider to be resolved.

To describe recovery in a form that applies to other samples, we fit the recovered fraction of the classified companions in all three samples as a function of separation and magnitude difference with
\begin{equation}
P(\rho,\dmag)=\frac{p_{\rm max}}{1+\exp\left[-k\left(\ln\rho-\ln\theta_{50}\right)\right]},\label{eq:P}
\end{equation}
\begin{equation}
\theta_{50}(\dmag)=a+\left(\dmag/b\right)^{c}\ {\rm arcsec},\label{eq:theta}
\end{equation}
where $\theta_{50}$ is the separation at which half of the companions that DR4 can recover are recovered, $p_{\rm max}$ is the recovered fraction well outside this limit, and $k$ sets how abruptly recovery turns on. We exclude companions to primaries brighter than $G=6$, around which DR4 misses many companions (Section~\ref{sec:bright}). The best-fitting parameters are $a=0\farcs184$, $b=6.35$, $c=3.27$, $k=8.7$, and $p_{\rm max}=0.96$ (Appendix~\ref{app:curve}), and the resulting curve is listed in Table~\ref{tab:theta}. Near-equal-brightness pairs reach this point at $0\farcs18$, companions 3\,mag fainter than the primary at $0\farcs27$, and companions 5\,mag fainter at $0\farcs64$. At any contrast, the recovered fraction rises from about 20\% to 75\% over only a one-third increase in separation. Because $\dmag$ is a red-optical imaging contrast and red companions are fainter in $G$ (Appendix~\ref{app:validation}), applying Equation~(\ref{eq:theta}) to $G$-band contrasts is slightly conservative.

The curve describes all three samples, predicting 502, 559, and 1491 recoveries for the classified SOAR \tess, Robo-AO \kepler, and SOAR 2016--2018 companions, where 487, 554, and 1510 are observed (Figure~\ref{fig:curve}), as well as the 25\,pc sample (Section~\ref{sec:bright}). Fitted alone, the two SOAR samples give values of $\theta_{50}$ within 11\% of the combined curve for magnitude differences up to 3 but bracket it at a magnitude difference of 5, at $0\farcs59$ for the SOAR 2016--2018 pairs and $0\farcs76$ for SOAR \tess, so the curve slightly overpredicts the recovery of the faintest SOAR \tess\ companions (120 of 147 at least 4\,mag fainter are recovered, where 133 are predicted).

Compared with the DR2 50\% recovery curve of the DR2 recovery study, approximated in Survey III as $\theta_{50}=0\farcs5+(\Delta G/5)^{2.5}$, DR4 resolves companions up to 4\,mag fainter than the primary 2.6 to 2.9 times closer, and those 5--6\,mag fainter 2.0 to 2.3 times closer (Table~\ref{tab:theta}); 67\% of our companions lie inside the DR2 curve but only 33\% inside the DR4 curve. Below $0\farcs5$, the DR2 curve is an extrapolation, and an optimistic one for near-equal pairs, which DR3 recovered half the time only near $0\farcs6$ \citep{ElBadry2024}; DR4 resolves such pairs more than three times closer than DR3. Running the same matching procedure on DR2 and DR4 for the 116 Robo-AO companions within $1''$ confirms the gain directly: DR2 recovers 25 and DR4 89, and of the 43 within $0\farcs5$, DR4 recovers 32 and DR2 none (Appendix~\ref{app:dr2}).

\begin{figure*}[t]
\centering
\includegraphics[width=0.85\textwidth]{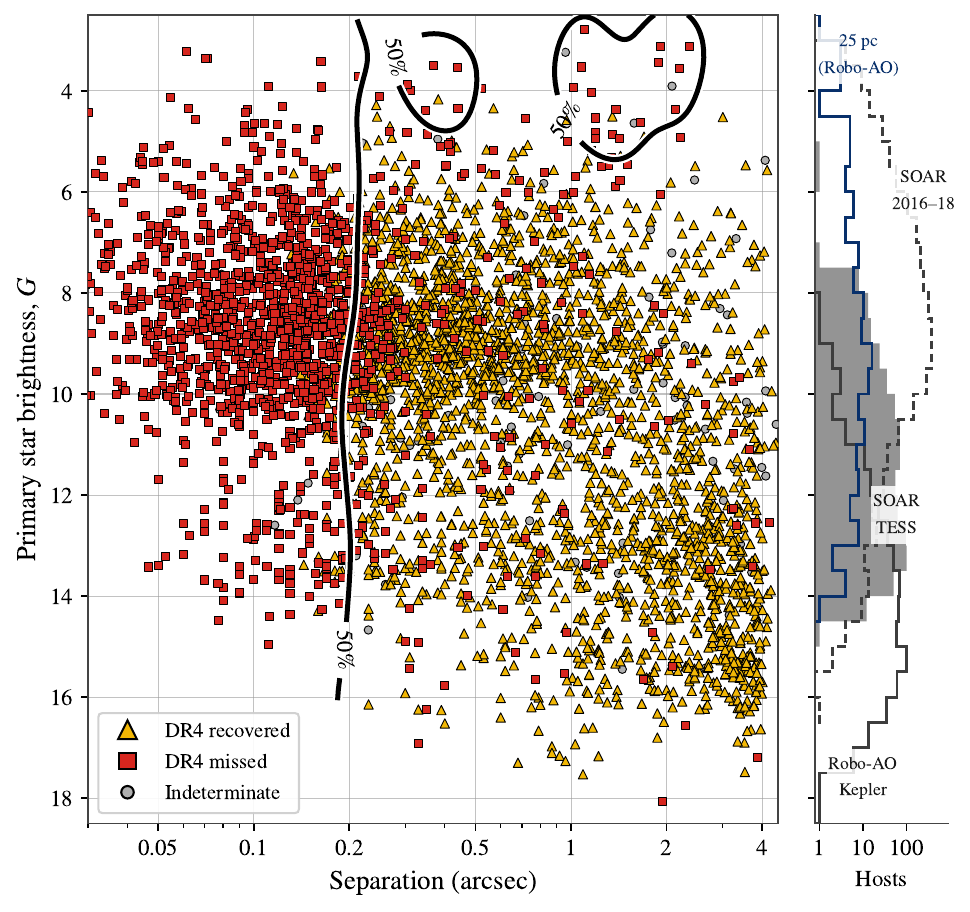}
\caption{As Figure~\ref{fig:map}, but without the companions recovered only outside the main catalog and with companions plotted by separation and the brightness of the primary star, including the companions to stars within 25\,pc (Appendix~\ref{app:pc25}). $G$ is the pre-DR4 \gaia\ magnitude of the primary: the \tess\ Input Catalog magnitude of the system for the \kepler\ and \tess\ hosts and the DR2 magnitude of the primary for the SOAR 2016--2018 pairs, each deblended using the imaging contrast, and for the 25\,pc stars the \gaia\ EDR3 magnitude of the target, or the DR4 magnitude of its counterpart when there is no EDR3 magnitude. The solid line marks where the recovered fraction of classified companions, interpolated with a Gaussian kernel, reaches 50\%, and is omitted where too few companions constrain it. The side panel shows the distributions of primary brightness, on a logarithmic scale, for the SOAR \tess\ hosts (filled), the Robo-AO \kepler\ hosts (solid outline), the SOAR 2016--2018 primaries (dashed outline), and the 25\,pc stars (blue outline). The 50\% recovery separation shows no clear trend with primary brightness from $G\approx6$ to 16, but DR4 recovers few companions to stars brighter than $G\approx6$, even at separations near $2''$.}
\label{fig:brightness}
\end{figure*}

\subsection{Companions Outside the Main Catalog}\label{sec:other}

Some 8.7 million DR4 sources with acceptable astrometry but no valid $G$ photometry appear only in \tbl{all\_source\_astrometry} \citep{Fabricius2026}, and sources found around stars with close neighbors by the Source Environment Analysis pipeline (SEAPipe) are listed in \tbl{gaia\_source\_environment} \citep{Harrison2026}. Searching these tables for the 1505 companions missed in the main catalog (Appendix~\ref{app:other}) recovers 183 more: 143 SEAPipe sources, nearly all within $0\farcs4$, and 40 sources with good astrometry but no reliable calibrated photometry. This raises the recovered fraction of classified SOAR companions between $0\farcs15$ and $0\farcs25$ from 46\% to 64\% and moves the 50\% recovery curve inward by 10\%--15\% for magnitude differences up to 5, to $0\farcs17$ for near-equal-brightness pairs (Table~\ref{tab:theta}). Within $0\farcs15$, however, these tables add only 9 of the 983 SOAR companions.

\subsection{Dependence on Primary Brightness}\label{sec:bright}

Because the three samples span primaries from $G\approx6$ to 16, we can test whether DR4 resolves close companions as well around faint stars as around bright ones. Across this range, the 50\% recovery contour remains near $0\farcs2$ (Figure~\ref{fig:brightness}). Allowing $\theta_{50}$ to scale with primary brightness gives a change of $+4$\% between $G=10$ and 16 ($-2$\% to $+11$\% at 95\% confidence) without significantly improving the fit (Appendix~\ref{app:curve}).

Around stars brighter than $G=6$, however, DR4 misses many companions. For the SOAR 2016--2018 pairs with such primaries, DR4 recovers 52 of 174 classified companions where the curve predicts 83, although around primaries between $G=6$ and 7 it recovers 141 of 297, in agreement with the 145 predicted. The 25\,pc sample, which reaches $G\approx3$, shows the same behavior (Appendix~\ref{app:pc25}). For the 127 classified companions to primaries between $G=6$ and 14, DR4 recovers 113, in close agreement with the 117 predicted, but around primaries brighter than $G=6$ it recovers only 4 of 17, where the curve predicts 16. Each deficit has a chance probability below $10^{-14}$, and neither reflects orbital motion. Around each of the 30 missed 2016--2018 pairs that the curve predicts DR4 should recover with a probability above 80\%, all measured within 1.5\,yr of J2017.5, and each of the 13 missed 25\,pc companions, DR4 lists no other source within $3''$ of the primary, so these companions are missing from DR4 rather than displaced by orbital or proper motion (Appendices~\ref{app:motion} and \ref{app:pc25}). All 13 of these 25\,pc companions belong to catalogued visual binaries \citep{Mason2001}, so they are not spurious detections. \gaia\ was not originally designed to observe stars brighter than $G\approx6$, which it reaches only through modified on-board detection \citep{Delgado2026}, and DR4 has known problems with bright pairs: a defective filter removed 273 pairs with primaries brighter than $G=7$ from its resolved-pair catalog \citep{Dsilva2026}, and even the two components of $\alpha$~Centauri are absent from its astrometry \citep{GaiaDR4}. The curve should therefore apply to primaries between $G\approx6$ and 16 whose companions lie well above the faint limit of \gaia, but not to stars brighter than $G\approx6$.

\subsection{Target Identification in Newly Resolved Pairs}\label{sec:ambiguous}

At the closest separations, DR4 often resolves a near-equal-brightness pair that earlier catalogs listed as a single star, and the pre-DR4 position of the target falls between the two DR4 sources. Of the 305 companions recovered within $0\farcs25$, 127 are in such fields. Their DR4 separations match the imaging closely, so we count them as recovered, but requiring a unique identification of the target would lower the recovered fraction within $0\farcs25$ from 21\% to 9\% for SOAR \tess\ and from 18\% to 11\% for SOAR 2016--2018 (Table~\ref{tab:acc}). In 93 fields with wider pairs, the pre-DR4 astrometry of the target matched the fainter star of the pair (Appendix~\ref{app:rules}). A crossmatch by nearest neighbor or by source identifiers from earlier releases can assign the target to either component, which affects its derived properties and, for planet hosts, any correction for transit dilution.

\subsection{Implications for Companion Searches}\label{sec:implications}

For companions wider than about $0\farcs3$ with moderate contrast, DR4 now lists the large majority of the companions that imaging surveys detect, and it does so uniformly for every star in the sky. DR4 therefore offers a fast way to find wider companions in large samples and to estimate multiplicity beyond a few tenths of an arcsecond.

At smaller separations, however, DR4 does not replace high-resolution imaging. It recovers almost none of our companions within $0\farcs15$ and fewer than half of those within $0\farcs2$, even when the companion is nearly as bright as the primary. At the median distances of our three samples, 131, 444, and 889\,pc, the $0\farcs18$ limit corresponds to roughly 25, 80, and 160\,au. This range spans the peak of the separation distribution of companions to solar-type stars \citep{Raghavan2010}, and for planet hosts it is the range in which companions most strongly affect planet formation \citep{Kraus2016,Lester2021} and dilute transits most severely. The absence of a second DR4 source therefore does not exclude a close, bright companion, and high-resolution imaging remains necessary to rule one out.

The brightest stars are a second exception. Stars brighter than $G\approx6$ include many of the nearest stars, the principal targets of radial-velocity and direct-imaging planet searches, and around them DR4 says little about whether even a bright companion is present.

Even where DR4 does list a companion, high-resolution imaging remains complementary. DR4 tests the physical association of the pairs it resolves with full astrometry \citep{Dsilva2026}, but its colors of close companions are unreliable (Section~\ref{sec:guide}), and \gaia\ ended its science observations in January 2025,\footnote{\url{https://www.esa.int/Science_Exploration/Space_Science/Gaia}} so imaging must now supply the colors, masses, and new astrometric epochs of close pairs, and identify which star of a newly resolved pair is the target. \gaia\ and high-resolution imaging also inform each other: DR4 solutions in which one star of a resolved pair accelerates relative to the other can reveal an unresolved third star, which SOAR speckle imaging has resolved at $0\farcs11$ and $0\farcs22$ \citep{Dsilva2026,Tokovinin2026}, and DR4 independently confirms 93\% of the Robo-AO \kepler\ companions between $1''$ and $2''$, most of them detected before the first \gaia\ release.

Companions inside the DR4 limit are not necessarily invisible to \gaia, however. An unresolved or partly resolved companion raises the renormalized unit weight error (RUWE) of its host, and a companion on a short orbit adds scatter to its radial velocities; both signatures have been used to flag likely companions \citep{Belokurov2020,Wood2021,Chance2025}. Of the 1087 hosts in the two SOAR samples whose closest imaged companion lies within $0\farcs2$ and is not recovered, 98\% have a DR4 RUWE above 1.4, including 94\% of the 108 SOAR \tess\ hosts, which were selected without regard to RUWE, compared with 5\% of the \kepler\ and \tess\ hosts whose closest companion lies beyond $2''$. Most of these companions are within 2\,mag of their primaries (84\%), so a RUWE below 1.4 does not rule out a fainter close companion. The RUWE also provides no information on the separation, brightness, or color of a companion.

\section{Conclusions}\label{sec:conclusions}

We have used 4300 companions from three complementary high-resolution imaging samples to measure the sensitivity of \gaia\ DR4 to close stellar companions. DR4 resolves companions at least two to three times closer than DR2, following $\theta_{50}=0\farcs184+(\dmag/6.35)^{3.27}$ arcsec for primaries between $G\approx6$ and 16 in each sample and in an independent sample of stars within 25\,pc, and its tables outside the main catalog move this limit 10\%--15\% closer.

Within $0\farcs15$, however, DR4 recovers almost none of our companions, and around stars brighter than $G\approx6$ it misses even bright companions near $2''$. High-resolution imaging therefore remains necessary to find companions within about $0\farcs2$ and around the brightest stars, and to measure the colors and orbits of the pairs that DR4 resolves.

The final \gaia\ release, DR5, is expected no earlier than the end of 2030\footnote{\url{https://www.cosmos.esa.int/web/gaia/release}} and may resolve near-equal-brightness pairs down to about $0\farcs1$ \citep{ElBadry2024,Harrison2026}.

\section{A Practical Guide to Close Companions in Gaia DR4}\label{sec:guide}

Based on these results, we recommend the following approach to searching DR4 for close companions.

\begin{enumerate}
\item \textit{Search the main catalog first, around the right star.} Query \tbl{gaia\_source} within a few arcseconds of the target, whose positions refer to J2017.5. Within about $0\farcs3$, DR4 may list two sources where earlier releases listed one, so identify the target by comparing positions, proper motions, and the combined DR4 brightness with pre-DR4 values, rather than by nearest neighbor or by identifiers from earlier releases (Section~\ref{sec:ambiguous}).
\item \textit{Use the recovery curve to interpret what is missing.} A companion at $\theta_{50}$ (Equation~(\ref{eq:theta}) and Table~\ref{tab:theta}) has roughly an even chance of appearing as a separate source, and one wider than $1.4\,\theta_{50}$ about a 90\% chance. The curve is an average over the sky; near $\theta_{50}$, recovery also depends on the local scanning geometry and crowding. Inside $\theta_{50}$, and always within $0\farcs15$, the absence of a source says little about whether a companion is present. Equations~(\ref{eq:P}) and (\ref{eq:theta}) can also model the incompleteness of DR4-based searches for common-proper-motion companions.
\item \textit{Then search the tables outside the main catalog.} Sources in \tbl{all\_source\_astrometry} with \tbl{quality\_flag}~$=0$ and \tbl{in\_gaia\_source} false have good astrometry but no reliable photometry, and SEAPipe sources in \tbl{gaia\_source\_environment} add companions between about $0\farcs15$ and $0\farcs4$. Use \tbl{all\_source\_match} to avoid counting a star twice, and treat sources with other quality flags, which are often spurious, only as hints.
\item \textit{Treat the photometry of close pairs with caution.} Within about $0\farcs5$, DR4 magnitude differences can differ from the imaging contrast by more than 1\,mag (Appendix~\ref{app:validation}), and the BP and RP photometry is affected by neighbors up to $2''$ away \citep{Fabricius2026}. For pairs resolved with full astrometry, the resolved-pair catalogs (\tbl{nss\_resolved\_pair} and \tbl{optical\_pair}) assess whether the two stars are associated \citep{Dsilva2026}.
\item \textit{Use indirect indicators inside the limit.} Among our hosts with unrecovered companions within $0\farcs2$, 98\% have a RUWE above 1.4, although a high value alone does not give the probability that a star has a companion, a low value does not exclude a faint one, and thresholds calibrated on DR3 should be revisited because DR4 rescales the RUWE \citep{Hernandez2026}. The image-shape statistics \tbl{ipd\_frac\_multi\_peak} and \tbl{ipd\_gof\_harmonic\_amplitude} identify partly resolved pairs, which DR4 excludes from its astrometric orbit solutions \citep{Arenou2026}.
\item \textit{Treat stars brighter than $G\approx6$ separately.} DR4 often lists no companion around these stars even at $2''$, and sometimes no source at all. The bright-star and resolved-pair orbit tables may help \citep{Delgado2026,Babusiaux2026}, but high-resolution imaging is needed.
\item \textit{Allow for orbital motion around nearby stars.} Companions within $1''$ of stars within a few tens of parsecs can move by more than $0\farcs1$ between an imaging epoch and J2017.5 (Appendix~\ref{app:pc25}).
\item \textit{Confirm with high-resolution imaging.} Wherever DR4 cannot exclude a companion, or the contrast, color, or orbit of a companion is needed, high-resolution imaging remains the definitive test.
\end{enumerate}

\begin{acknowledgments}
We thank the staff of Palomar Observatory and Kitt Peak National
Observatory for supporting the Robo-AO observations used in this work.
The original Robo-AO instrument was developed with support from the
National Science Foundation (AST-0906060, AST-0960343, and AST-1207891),
the Inter-University Centre for Astronomy and Astrophysics (IUCAA),
the Mt.\ Cuba Astronomical Foundation, and a gift from Samuel Oschin.
The Kitt Peak deployment was a collaboration among the California
Institute of Technology, the University of Hawai`i, the University of
North Carolina at Chapel Hill, IUCAA, and National Central University
in Taiwan. We acknowledge NSF and NOAO for access to the Kitt Peak
2.1-m telescope, and the Murty family, the John Templeton Foundation,
and the Mt.\ Cuba Astronomical Foundation for supporting Robo-AO
at Kitt Peak.

We thank the SOAR and CTIO staff and the TESS Follow-up Observing
Program community for supporting the speckle imaging survey.
The SOAR observations used in this work were obtained with HRCam.
The Southern Astrophysical Research (SOAR) Telescope is a partnership
among Brazil's Minist\'{e}rio da Ci\^{e}ncia, Tecnologia e Inova\c{c}\~{o}es,
NSF's NOIRLab, the University of North Carolina at Chapel Hill, and
Michigan State University.

This research uses services or data provided by the Astro Data Lab at NSF's NOIRLab. NOIRLab is operated by the Association of Universities for Research in Astronomy (AURA), Inc.\ under a cooperative agreement with the National Science Foundation. This work has made use of data from the European Space Agency (ESA) mission \gaia\ (\url{https://www.cosmos.esa.int/gaia}), processed by the \gaia\ Data Processing and Analysis Consortium (DPAC, \url{https://www.cosmos.esa.int/web/gaia/dpac/consortium}). Funding for the DPAC has been provided by national institutions, in particular the institutions participating in the \gaia\ Multilateral Agreement. This research has made use of the SIMBAD database and the VizieR catalogue access tool, operated at CDS, Strasbourg, France, and of the Washington Double Star Catalog maintained at the U.S. Naval Observatory.

Anthropic's AI tool ``Claude Opus 5.5'' was used for code development and collecting published data. AI-generated content was reviewed and edited by the authors, who take responsibility for the content of this manuscript.
\end{acknowledgments}

\facilities{SOAR (HRCam), PO:1.5m (Robo-AO), KPNO:2.1m (Robo-AO), Gaia}

\software{NumPy \citep{Harris2020}, SciPy \citep{Virtanen2020}, pandas \citep{McKinney2010}, Matplotlib \citep{Hunter2007}}

\appendix

\section{Crossmatch Method}\label{app:method}

\subsection{Inputs}\label{app:inputs}

The Robo-AO \kepler\ sample is the machine-readable Table~2 of the DR2 recovery study, with one duplicated measurement (KOI 3324) removed. Its contrasts are in LP600 for 506 measurements, $i$ or $i'$ for 27, and an unspecified visible filter for 67, whose approximate epochs can be shifted by $\pm1$\,yr without changing any classification. The SOAR \tess\ sample is the latest-detection census of Survey III, in which 64 of the 731 measurements have no published position angle. For TIC 317546777, the catalogued separations and position angles of both companions are almost exactly half of the values measured from the original speckle autocorrelation function with the pixel scale of the $2\times2$ binned mode used for \tess\ follow-up \citep{Tokovinin2022}, so we adopt the remeasured values ($0\farcs773$ at $78\fdg2$ and $2\farcs771$ at $290\fdg6$), and DR4 lists sources at $0\farcs769$ and $2\farcs762$.

For the SOAR 2016--2018 sample, we retrieved the 5580 measurements of resolved pairs of \citet{Tokovinin2018b} and \citet{Tokovinin2019} from VizieR. Their position angles are known only modulo $180^\circ$ unless the quadrant was determined \citep{Tokovinin2019}, as it was for 58\% of the pairs we use. We kept pairs measured relative to their primary (component labels empty or beginning with A), merged 255 entries of the same pair listed under different spellings of its designation, and adopted the measurement closest to J2017.5. Excluding four systems whose primaries are SOAR \tess\ or Robo-AO targets leaves 2969 pairs in 2827 systems. The program has published similar catalogs for later years \citep[e.g.,][]{Tokovinin2020,Tokovinin2021}, but we use only the 2016--2018 measurements, which bracket J2017.5, because two to three years later orbital motion would carry a growing fraction of the nearby pairs outside our matching tolerance (Appendix~\ref{app:motion}).

We retrieved all \tbl{gaia\_source} sources (DOI: 10.17876/gaia/dr.4/1) around each target star, within $12''$ for the \kepler\ and \tess\ hosts and within $8''$ of the Hipparcos position or $15''$ of the catalog position for the SOAR 2016--2018 primaries, together with the DR4 tables outside the main catalog for the same fields (Appendix~\ref{app:other}).

\subsection{Identifying the Target Star}\label{app:target}

Following Survey III, we ranked the DR4 candidates within $5''$ of each \kepler\ and \tess\ target by $s=(\delta/0\farcs7)^2+\min(\chi_\mu^2,9)+\min(\chi_\varpi^2,9)+0.15\min[(G-G_{\rm TIC})^2,9]$, where $\delta$ is the offset from the pre-DR4 position and $\chi_\mu$ and $\chi_\varpi$ are the proper-motion and parallax differences scaled by $\max(3\,{\rm mas\,yr^{-1}},0.15\mu)$ and $\max(0.6\,{\rm mas},0.2\varpi)$. The reference astrometry is from Survey III for 186 SOAR \tess\ fields, from the \tess\ Input Catalog \citep{Stassun2019} for 483 SOAR \tess\ and 556 Robo-AO fields, and from the survey coordinates for 19 SOAR \tess\ fields. For KOI 268, the \tess\ Input Catalog entry carries the DR2 identifier of a companion $1\farcs8$ from the host, so we take the host to be the $G=10.6$ DR4 source, which has the identifier of the primary in the DR2 recovery study. Candidates more than 2.5\,mag fainter than the pre-DR4 $G$ magnitude of the target are excluded, which corrects the primary in three fields and leaves two without a plausible counterpart. For the 79\% of SOAR 2016--2018 pairs with Hipparcos primaries, we propagated the position of the Hipparcos new reduction \citep{vanLeeuwen2007} to J2017.5 and ranked the DR4 sources within $8''$ in the same way, with the Hipparcos proper motion, parallax, and $H_p$ magnitude as references. For the others, we propagated each DR4 source within $15''$ back to J2000 and took the brightest within $2''$ of the published position, which for the 2016--2017 measurements is that of the Washington Double Star Catalog \citep{Mason2001}. For 66 SOAR 2016--2018 pairs, neither route finds a plausible DR4 primary. When the two best candidates differ by less than 0.6 in $s$ and less than $0\farcs25$ in offset, as happens when DR4 resolves a near-equal-brightness pair that earlier catalogs did not, we consider the target ambiguous (Section~\ref{sec:ambiguous}). Apart from the correction for KOI 268, the match uses no \gaia\ source identifiers.

For the tests of primary brightness, we use pre-DR4 magnitudes that do not depend on whether DR4 resolves the pair: the \tess\ Input Catalog $G$ magnitude of the system for the \kepler\ and \tess\ hosts, and for the SOAR 2016--2018 pairs the DR2 magnitude of the brightest DR2 source within $1\farcs5$ of the DR4 primary, moved to J2015.5 with its proper motion, each deblended with the imaging contrast. For the 276 SOAR 2016--2018 pairs without such a source, we use the deblended DR4 magnitude.

\subsection{Matching Rules}\label{app:rules}

A companion is recovered when exactly one DR4 source lies within a strict tolerance of its predicted position,
\begin{equation}
r_s=\min\left[0\farcs35,\,0.6\rho,\,\max(r_0,\,4\sigma,\,0.1\rho)\right],
\end{equation}
where $\rho$ is the imaging separation, $\sigma$ combines the published uncertainties in separation and position angle (with floors of 3.8\,mas and $0\fdg95$ for SOAR and $0\farcs035$ and $3^\circ$ for Robo-AO), and $r_0$ is $0\farcs075$ for SOAR and $0\farcs12$ for Robo-AO. It is missed when no DR4 source lies within the looser tolerance $r_l=\min[0\farcs55,0.8\rho,\max(2r_s,0\farcs15)]$ of its predicted position or within $r_s$ of the position reflected through the primary. It is indeterminate when more than one source lies within $r_s$, when a source lies only within $r_l$, when the position angle is unpublished, or when the target is ambiguous or missing; for an ambiguous target, we accept a match if exactly one pair of DR4 sources reproduces the imaged separation and position angle. A single source within $r_s$ of the reflected position, with none at the predicted position, also counts as a recovery. We include these 143 pairs (15 Robo-AO \kepler, 28 SOAR \tess, and 100 SOAR 2016--2018) on the assumption that the offset arises either from the quadrant ambiguity of speckle interferometry or from confusion over which star of the pair is the primary. In 93 of them, the reflected source is brighter than our DR4 primary by the imaging contrast to within 1\,mag, so the pre-DR4 astrometry of the target matched the fainter star; we then take the brighter source as the primary. The other 50 are mostly pairs within 1\,mag of equal brightness (33, including all 10 Robo-AO cases, which lie within 0.4\,mag), for which either star may be called the primary, and only two lie beyond $1\farcs8$, where the controls find chance matches. For the 1249 SOAR 2016--2018 pairs whose quadrant was not determined, a single source within $r_s$ of either position counts as recovered, which accounts for 279 recoveries. Because these rules double the area searched, they also admit chance matches, which the rotated controls of Appendix~\ref{app:validation} limit to 22 in 8330 trials. Inner subsystems are matched relative to their reference component, and a DR4 pair counts only once per system and epoch. Uncertainties on recovered fractions are 95\% intervals from 5000 bootstrap resamples of host stars, with one-sided 95\% Clopper--Pearson limits for bins without recoveries.

\subsection{Motion between the Imaging and DR4 Epochs}\label{app:motion}

The imaging epochs range from 2012 to 2024. We propagate each DR4 source from J2017.5 to the imaging epoch with its own proper motion before comparing its offset from the primary with the imaging; when either source of a pair lacks a proper motion, we use their J2017.5 offset directly. To estimate the effect of orbital motion, we simulated 4000 orbits for each of the 4165 companions whose host has a DR4 parallax, with a total mass of $1.2\,M_\odot$, isotropic orientations, uniform phases, eccentricities uniform between 0 and 0.9, and semimajor axes matched to the imaged projected separation. Between the imaging epochs and J2017.5, we expect 85 companions to move farther than $r_s$, 57 of them in pairs closer than $0\farcs15$, which DR4 does not resolve in any case, and 8.5 among the 535 missed companions beyond $0\farcs15$, so orbital motion has a negligible effect on the recovered fractions. It also does not explain the deficit around the brightest primaries: of the 84 SOAR 2016--2018 pairs beyond $0\farcs25$ with primaries brighter than $G=6$, we expect only 1.4 to have moved outside $r_s$, and none among those missed. Many of these primaries are stars of spectral type A or B, for which a total mass of 3--5\,$M_\odot$ would increase the predicted motion by a factor of 1.6--2, but the absence of any other DR4 source within $3''$ of the missed pairs (Section~\ref{sec:bright}) does not depend on the assumed mass. The effect grows quickly with the time from J2017.5, however. Had the same pairs been measured in mid-2019 or mid-2020, we would expect 6\% or 10\% of those beyond $0\farcs15$ to lie outside $r_s$, rising to 16\% or 26\% for systems within 100\,pc, compared with 1\% for the measurements we use. For systems beyond 100\,pc, the effect remains negligible at either epoch.

\section{Validation of the Crossmatch}\label{app:validation}

\emph{Controls and tolerances.} Rotating every imaging position angle by $\pm90^\circ$ yields no matches in 1326 SOAR \tess\ trials, 12 in 1198 Robo-AO trials, all beyond $1\farcs8$, and 10 in 5806 SOAR 2016--2018 trials, eight of them around four pairs within $0\farcs16$ that DR4 misses at the imaged position angle. Scaling both tolerances by 0.75 changes 24 of the 4300 classifications, three of them within $0\farcs25$. For the 1078 SOAR 2016--2018 pairs that can be classified at two epochs, the second-closest measurement gives the same outcome for all but one.

\emph{Photometry.} Requiring the DR4 magnitude difference to match the imaging contrast within 1.8\,mag (SOAR) or 1.4\,mag (Robo-AO) would turn 81 recoveries into indeterminate cases, 67 of them within $1''$. Beyond $1''$, the median $\Delta G-\dmag$ is $+0.14$\,mag for SOAR \tess\ in $I$ and $+0.08$\,mag for Robo-AO in LP600 and grows with the color difference between the components (0.60 and 0.29\,mag per mag of $G_{\rm BP}-G_{\rm RP}$), as expected for red companions. Within $0\farcs5$, however, the DR4 magnitude difference is often much smaller than the imaging contrast (16th percentiles of $-1.4$ and $-2.1$\,mag), consistent with the uncertain photometry of close pairs in DR4 \citep{Fabricius2026}, so we match on positions alone. For the classified SOAR 2016--2018 pairs measured in $I$ and in $y$, the fitted curve predicts 1338 and 152 recoveries, where 1366 and 143 are observed.

\emph{Solution types and faint secondaries.} Only 6 of the 1645 companions recovered within $1''$ have two-parameter DR4 solutions, and counting only five- and six-parameter secondaries changes the SOAR \tess\ recovered fraction between $0\farcs25$ and $1''$ from 78\% to 77\%. Excluding the 27 \kepler\ and \tess\ companions whose secondaries may be fainter than $G=19$ changes no recovered fraction by more than 3 percentage points.

\emph{Missed wide companions.} Of the 11 \kepler\ and \tess\ companions missed between $1''$ and $2''$, nine are faint, with magnitude differences of at least 3.49 or, for KOI 3790, an estimated secondary magnitude of $G\approx21$. TIC 463402815 ($1\farcs42$, $\dmag=1.1$) appears in \tbl{all\_source\_astrometry} and the SEAPipe table but not in the main catalog (Appendix~\ref{app:other}). KOI 6311 ($1\farcs75$, $\dmag=0.83$) was a low-significance detection in a single Robo-AO image of modest quality, where it resembles an extension of the stellar image; it was not seen in other high-resolution imaging \citep{Furlan2017} and has no DR4 counterpart in any table, so it is probably not real. Of the 24 SOAR 2016--2018 pairs missed between $1''$ and $2''$, 13 have primaries brighter than $G=6$ and eight have magnitude differences of at least 3.1.

\emph{The closest pairs.} The DR4 separations of the five Robo-AO companions recovered within $0\farcs25$ range from $0\farcs187$ to $0\farcs236$, and for KOI 190 the DR4 value ($0\farcs187$) agrees with Keck/NIRC2 imaging ($0\farcs180\pm0\farcs010$; \citealt{Baranec2016}). For the 34 SOAR \tess\ companions recovered within $0\farcs25$, the DR4 and imaging separations differ by $-0\farcs018$ to $+0\farcs011$, with a median position-angle residual of $0\fdg6$. The 12 SOAR 2016--2018 pairs recovered within $0\farcs15$ lie between $0\farcs120$ and $0\farcs150$, and all have DR4 magnitude differences below 1\,mag.

\section{Fitting the Recovery Limit}\label{app:curve}

We fit Equations~(\ref{eq:P}) and (\ref{eq:theta}) by maximum likelihood to the 3934 classified companions within $4''$ with a published contrast, around 3745 host stars, excluding primaries brighter than $G=6$ and combining the three samples in their native contrasts, which agree with the DR4 magnitude differences of wide pairs to within about 0.1\,mag on average (Appendix~\ref{app:validation}). The 68\% intervals from 300 bootstrap resamples of host stars are $0\farcs182$--$0\farcs187$ for $a$, 6.19--6.57 for $b$, 3.06--3.43 for $c$, 8.3--9.3 for $k$, and 0.960--0.969 for $p_{\rm max}$. Counting the 160 indeterminate companions in this range as recovered, or as missed, changes $\theta_{50}$ by at most 3\% for magnitude differences up to 5 and gives $p_{\rm max}=0.97$ or 0.92. Of the 1660 classified companions wider than $2\,\theta_{50}$, DR4 misses 56 (3.4\%), in similar numbers in each sample; 28 are at least 3\,mag fainter than their primaries and 10 appear in the DR4 tables outside the main catalog, and the rest may include both genuine omissions and spurious imaging detections. The fit is constrained by 37 classified companions with magnitude differences of 6 or more, and we do not extrapolate it beyond that. The 2690 SOAR 2016--2018 pairs dominate the fit, and fitting the 1244 \kepler\ and \tess\ companions alone gives $\theta_{50}$ within 3\% of the combined fit for magnitude differences up to 2 and $0\farcs74$ at a magnitude difference of 5.

To test for a dependence on primary brightness, we replaced $\ln\theta_{50}$ with $\ln\theta_{50}+\gamma(G_1-13)$, where $G_1$ is the pre-DR4 magnitude of the primary (Appendix~\ref{app:target}), for the 3730 classified companions with this magnitude. The best fit is $\gamma=0.007$\,mag$^{-1}$ ($+0.002$ to $+0.012$ at 68\%), a change in $\theta_{50}$ between $G_1=10$ and 16 of $+4$\% ($+1$\% to $+7$\% at 68\% and $-2$\% to $+11$\% at 95\%), and the additional parameter improves the log-likelihood by only 0.70. Before computing any recovery rate by brightness, we also defined bright ($G\le13$) and faint primaries, binned the companions of the two SOAR samples between $0\farcs25$ and $1''$ in separation and contrast, and retained cells with at least five host stars in each class. The six qualifying cells contain 584 bright-primary and 39 faint-primary companions, and the weighted bright-minus-faint difference in recovered fraction is $+6$ percentage points (95\% interval $-4$ to $+17$). Because the DR4 system magnitude includes the secondary only when it is recovered, we repeated the test with the pre-DR4 magnitude, obtaining $-1$ ($-8$ to $+7$) in the same cells and $+9$ ($-1$ to $+20$) when the cells are selected again. None of these differences is significant.

\section{Matched DR2 and DR4 Comparison}\label{app:dr2}

For the 116 Robo-AO companions within $1''$, we applied the same matching rules to DR2 (363 sources, via the NOIRLab Astro Data Lab) and DR4 (460 sources) within identical $12''$ regions around the \kepler\ Input Catalog positions, with reference epochs of J2015.5 \citep{Lindegren2018} and J2017.5, ranking targets by offset alone because those positions lack proper motions. Requiring a unique target identification lowers the DR2 and DR4 counts from 25 and 89 to 21 and 53.

The DR2 recovery study reported 13 of these companions as recovered, requiring agreement within $0\farcs2$ in separation and 1\,mag in magnitude difference but not using the position angle. Our blind match, compared with the published flags only after both runs were complete, reproduces 11 of the 13 published recoveries with the same \gaia\ sources; the other two published pairs lie far from the imaged position angle. Each of the 14 additional DR2 recoveries in our match involves a source with a two-parameter solution, the secondary in 13 cases and the primary in one, whereas every published recovery pairs two five-parameter sources. Such sources were present in the 2018 input, since 22 of the published DR2 primaries have two-parameter solutions, and we have not identified which step of that procedure left these pairs unrecovered. Restricted to pairs of five-parameter sources, our DR2 match recovers exactly the 11 published recoveries it reproduces.

\section{The Robo-AO 25 pc Sample}\label{app:pc25}

\emph{Inputs.} Of the 301 companions reported by the Robo-AO 25\,pc survey, 154 were measured in its $i'$ images, and we use all of them, although 99 are unconfirmed and some around very bright stars may be spurious. They orbit 149 stars, and their imaging epochs precede J2017.5 by 3.9 to 5.0 years. For the 116 hosts with \gaia\ EDR3 astrometry \citep{Gaia2021}, we propagated the EDR3 positions to J2017.5. For the other 33, many of them among the brightest stars in the survey, we used the Hipparcos new reduction \citep{vanLeeuwen2007} for 21 and SIMBAD for 12, with the $V$ magnitude in place of $G$ for the brightness screen of Appendix~\ref{app:target}. The target identification was unique for all 116 EDR3 hosts and for 25 of the other 33, ambiguous for six, and impossible for Castor and $\iota$~Leo, which have no main-catalog source within $12''$.

\emph{Classification.} Most companions within $1''$ of these nearby stars moved appreciably before J2017.5: in 2000 simulated orbits per companion, with masses from the spectral type of the primary and the imaging contrast \citep{Pecaut2013}, the median predicted displacement exceeds $r_s$ for 42 of the 62 companions within $1''$. We therefore applied two rules. The standard rule is that of Appendices~\ref{app:rules} and \ref{app:motion}. The orbit-aware rule accepts a DR4 source within $r_s$ of the central 95\% of the simulated positions, rotated to the imaged position angle, and requires a parallax greater than half that of the primary for sources with full astrometry and parallax uncertainties below 1\,mas. We count a companion as recovered if either rule finds a unique DR4 counterpart, as missed if neither finds any DR4 source near the predicted positions, and as indeterminate otherwise. The standard rule yields 98 recovered, 38 missed, and 18 indeterminate companions; the orbit-aware rule yields 106, 35, and 13; and the combination yields 117, 27, and 10. For the 116 EDR3 hosts, the expected number of chance matches to the orbit-aware acceptance regions is 0.5, and the rotated controls of the standard rule produce 3 matches in 308 trials.

\emph{Primary brightness.} In the combined classification, with $G$ the EDR3 magnitude of the target or, for 10 companions, the DR4 magnitude of its counterpart, DR4 recovers 4 of 17 classified companions to primaries brighter than $G=6$, 20 of 22 for $G=6$--8, 43 of 50 for $G=8$--10, and 50 of 55 for $G\ge10$, where Equations~(\ref{eq:P}) and (\ref{eq:theta}), evaluated at the imaging separation and $i'$ contrast, predict 16.2, 20.3, 45.2, and 51.4; six of the 23 companions to primaries brighter than $G=6$ are indeterminate. Although \citet{Salama2022} could not test their association, all 13 missed companions to these stars belong to visual binaries in the Washington Double Star Catalog \citep{Mason2001}, most of them measured tens to hundreds of times. The deficit around primaries brighter than $G=6$ does not depend on the rule: the standard rule recovers 2 of 16 classified companions (15.3 predicted), and the orbit-aware rule 4 of 17 (16.2 predicted). For three of the indeterminate companions of these stars, 13~Cet, $\alpha$~Com, and HD~158614, DR4 lists both components and publishes a resolved-pair orbit \citep{Babusiaux2026}, but our rules cannot match the imaged geometry uniquely; counting all three as recovered would give 7 of 20, where the curve predicts 19. For each of the 13 missed companions to these stars, which lie between $0\farcs5$ and $2\farcs4$ from primaries brighter than $G=5.5$, the DR4 main catalog lists no other source within $12''$, and the other DR4 tables hold a good counterpart for only one (Appendix~\ref{app:other}). Castor appears only in the DR4 table of bright-star astrometry, which has no photometry and is therefore excluded from the main catalog \citep{Fabricius2026}.
\section{DR4 Source Tables outside the Main Catalog}\label{app:other}

For every field, we retrieved all sources near the target in \tbl{all\_source\_astrometry} (joined to \tbl{all\_source\_photometry} and \tbl{all\_source\_flags}) and \tbl{gaia\_source\_environment}, together with the links between them in \tbl{all\_source\_match}, and for the \kepler\ and \tess\ fields also \tbl{crowded\_field\_source}, which is empty there because that analysis covers only a few very dense regions \citep{Mints2026}. We kept only sources not represented in the main catalog and, from \tbl{all\_source\_astrometry}, only those with \tbl{quality\_flag}~$=0$, which excludes sources with position errors above 100\,mas, fewer than five transits, superseded solutions, duplicates, and potentially spurious detections. A SEAPipe source linked to an admitted \tbl{all\_source\_astrometry} source was counted once, and positions at other reference epochs were moved to J2017.5 with their own proper motion or, when they have none, that of the primary.

Applying the rules of Appendix~\ref{app:rules} to the 1505 companions missed in the main catalog, with the same DR4 primary, recovers 183 (143 through SEAPipe and 40 through \tbl{all\_source\_astrometry}), makes 13 indeterminate, and leaves 1309 missed. Admitting all \tbl{all\_source\_astrometry} sources except duplicates and potentially spurious detections adds eight more recoveries. Refitting Equations~(\ref{eq:P}) and (\ref{eq:theta}) to the combined classification gives $a=0\farcs166$ (68\% interval $0\farcs165$--$0\farcs169$), $b=6.4$, $c=3.6$, $k=10.6$, and $p_{\rm max}=0.97$; the larger $k$ reflects a sharper transition, because the recoveries added by SEAPipe lie just inside the main-catalog limit.

None of the missed 25\,pc companions has a source with \tbl{quality\_flag}~$=0$ within $r_s$ of its position predicted without orbital motion. Among the bright primaries, the companion of 10~UMa (imaged at $0\farcs52$ in 2013) lies at $0\farcs36$ in \tbl{all\_source\_astrometry} at J2017.5, and DR4 publishes a 21\,yr resolved-pair orbit for the pair \citep{Babusiaux2026}; the companion of G~41-14 appears only as the losing solution of a duplicated source.

\bibliography{refs}{}
\bibliographystyle{aasjournalv7}

\end{document}